\documentclass[aps,twocolumn,floatfix,groupedaddress,nofootinbib]{revtex4-2}
\usepackage{csquotes}
\usepackage{ragged2e}
\usepackage[table,xcdraw]{xcolor}
\usepackage{graphicx,color}
\usepackage{rotating}
\usepackage{float}
\usepackage{lipsum}
\usepackage[caption=false]{subfig}
\usepackage{amsmath}
\usepackage{amssymb}
\usepackage{multirow}
\usepackage{dsfont}
\usepackage[normalem]{ulem}
\expandafter\let\csname equation*\endcsname\relax
\expandafter\let\csname endequation*\endcsname\relax

\renewcommand{\figurename}{Fig.}

\begin{document}

\title{Relativistic electron acceleration at the bow shock of Jupiter and beyond}

\author{Savvas Raptis$^{1,*}$} 
\author{Drew L. Turner$^{1}$, Damiano Caprioli$^{2}$, Jamey R. Szalay$^{3}$, George Clark$^{1}$, Colby C. Haggerty$^{4}$}

\affiliation{$^1$ The Johns Hopkins University Applied Physics Laboratory, Laurel, MD, USA \\
$^2$ Department of Astronomy \& Astrophysics and E. Fermi Institute, The University of Chicago, 5640 S Ellis Ave, Chicago, IL 60637, USA \\
$^3$ Department of Astrophysical Sciences, Princeton University, Princeton, NJ, USA\\
$^4$ Institute for Astronomy, University of Hawai‘i, Honolulu, HI 96822, USA}
\maketitle

$^*$ Corresponding author: \url{savvas.raptis@jhuapl.edu}

\subsection*{Summary Paragraph}
Collisionless shocks are ubiquitous in space plasmas throughout the Universe and are widely believed to be primary sites of cosmic ray acceleration \citep{ blandford1978particle,caprioli2014simulations}. The prevailing mechanism, diffusive shock acceleration, requires particles to repeatedly cross the shock front, gaining energy with each crossing. The maximum achievable energy is fundamentally constrained by the Hillas criterion, which relates the accelerator's physical scale to the maximum particle energy \citep{hillas1984origin}. However, the scarcity of direct observational constraints for acceleration sites  limits our ability to predict maximum particle energies across most astrophysical systems. Using data from NASA’s Juno spacecraft, we show the first direct evidence of relativistic electron acceleration ($\geq$ 1 MeV) upstream of Jupiter's bow shock, powered by a large-scale foreshock transient \citep{turner+18,raptis2025revealing}. Leveraging these and complementary Solar System observations, we propose a universal scaling law for the Hillas limit that empirically connects a transient's observable size to maximum particle energy. Applying this scaling to various environments, from planetary bow shocks \citep{masters+13} to protostellar jets \citep{ray2023outflows} and supernova remnants \citep{giuffrida2022supernova}, yields a simple model of maximum obtainable particle energies ranging from MeV scales up to $\sim$10s of GeV, and $\sim$10s of TeV, respectively, providing an observationally-grounded method for constraining maximum cosmic ray energies at astrophysical shocks \citep{aharonian2024high,hess2024acceleration}.
\subsection*{Introduction}

Collisionless shocks are ubiquitous structures in the universe, widely believed to be the primary sites where particles are accelerated to relativistic energies, contributing to the cosmic ray population \citep{ blandford1978particle,hillas1984origin,caprioli2014simulations,stasiewicz2025reinterpretation}.  The dominant mechanism, diffusive shock acceleration (DSA), describes how particles gain energy by repeatedly crossing a shock front. However, a long-standing challenge, known as the "injection problem", is that DSA is only efficient for particles that are energetic enough to outrun the shock, a process that depends on the shock inclination and strength, which is not fully understood in all regimes \citep{zank2001injection, park2015simultaneous, gupta+25}.

A promising solution lies in the dynamic environment of the foreshock ("precursor" in the Astrophysics community) \citep{drury83,turc+23}, which forms upstream of shocks under an oblique or quasi-parallel geometry, where the angle between the shock normal and the ambient magnetic field, $\theta_{Bn} \lesssim 45^\circ$. Within this region, large-scale structures known as foreshock transients can efficiently accelerate low-energy suprathermal particles to relativistic speeds. Recent observations at Earth's bow shock have demonstrated that these transients can accelerate electrons to about $1$ MeV through a powerful synergy of reinforced shock acceleration, pitch-angle scattering, and geometric trapping \citep{wilson+16, turner+18, liu2019relativistic, raptis2025revealing, shi2025compound}. 
The resulting particle spectra have been shown to be well described by a $E^{-1.5}$ power-law attributed to non-relativistic particles undergoing DSA at strong shocks, underscoring the effectiveness of this mechanism and positioning quasi-parallel shocks as exceptional particle accelerators \citep{caprioli2014simulations, park2015simultaneous, lalti+22, giuffrida2022supernova, jebaraj2024direct}.  Crucially, these transients (named within the Heliophysics community as: hot flow anomalies (HFAs), foreshock bubbles (FBs), and spontaneous HFAs (SHFAs)) are fundamental properties of collisionless shocks, forming in diverse plasma environments while scaling with the properties of the host system and its precursor/foreshock \citep{zhang2022dayside, burkholder2025mach}.

The universality of these transient processes is confirmed by observations throughout our solar system, with foreshock transients identified at Mercury \citep{collinson2012hot}, Venus \citep{collinson2014survey}, Mars \citep{collinson2014survey,collinson2015hot,shestakov2023planetary}, Earth \citep{turner+18,wilson+16,liu+19,shi2025compound,raptis2025revealing}, Jupiter \citep{valek2017hot}, and Saturn \citep{masters2009hot}. Critically, studies have shown that the physical scale of these transients correlates directly with the size of the primary planetary bow shock \citep{valek2017hot}.  Applying a principle equivalent to the Hillas limit \citep{hillas1984origin}, which connects an accelerator's size to the maximum particle energy, this scaling suggests a potential link between a shock system's global size and the maximum particle energy it can produce \citep{raptis2025revealing}, a hypothesis further supported by kinetic simulations that have consistently reproduced these structures across various parameters \citep{omidi2007formation, an2020formation,zhang2022dayside}.

In this work, we present direct evidence of relativistic ($>1$\,MeV) electrons upstream of Jupiter's bow shock, conclusively linking their acceleration to a foreshock transient. We demonstrate that the observed energies are consistent with predictions from a scaling law that connects the system size ($S$) to the acceleration region ($L$) in foreshock transients and subsequently to an upper energy limit ($E_{\text{max}}$). By validating this scaling with multi-planetary data, we extend our analysis to astrophysical objects, including protostellar jets and supernova remnants. This framework bridges the observational gap between Heliophysics and, Astrophysics, through the planetary examples within the solar system, offering an empirically grounded model for estimating the maximum particle energy based on the shock's system size and its upstream medium. This model can provide key insights into the formation of the cosmic ray spectrum.

\subsection*{Relativistic Electrons at the Jovian Bow Shock}
On October 1st, 2023, around 18:05 UTC, NASA's Juno spacecraft \cite{bolton2017juno} was inbound on an orbit at Jupiter, crossing the Jovian bow shock along its duskward flanks. The crossing occurred at approximately [+12.9, +60.5, -59.3] Jupiter radii ($R_J \approx 71,500$~km), in Jupiter Solar Orbital (JSO) coordinates. Prior to this, Juno probed the Jovian upstream region, obtaining observations from the local solar wind and foreshock environment. An overview of these observations is shown in Figure~\ref{fig:1} between 08:00 and 20:00 UTC. In the interval between approximately 11:00 and 13:00 UTC, the data reveal a series of localized disturbances associated with variations in ion density and the magnetic field, as well as the presence of energetic electrons. This activity appears to consist of two distinct foreshock transient events separated by about one hour: the first structure being a less developed, smaller-scale transient, while the second is a larger event with a more distinct signature across all properties shown in Figure~\ref{fig:1}.

Focusing on the more prominent second event, the most intense electron enhancements (Figure~\ref{fig:1}\textbf{(c)} - purple shaded area) constrain its duration to approximately 12:30--12:50 UTC. Single-spacecraft analysis on this transient (see Methods) yields an approximate scale length of $L \approx 3 \times 10^5$~km and an equivalent propagation speed with respect to the planetary shock of $v \approx 320$~km/s. The transient's characteristics: a disruption of the solar wind, evident plasma heating, a localized density decrease, and a magnetic field structure with a localized minimum (core) and a compressive edge (Figure~\ref{fig:1}\textbf{(a)},\textbf{(b)},\textbf{(e)}), are clear signatures of a foreshock transient \cite{zhang2022dayside}. Its scale corresponds to several Jupiter radii and is consistent with the expectations derived from observations at Earth and other planetary environments \citep{valek2017hot}. Notably, the peak electron energy during the observed transient is an order of magnitude higher than that observed at the subsequent bow shock crossing (Figure~\ref{fig:1}\textbf{c}). This finding supports the view that the most efficient particle acceleration to the highest energies can occur already in the upstream foreshock region, associated with a transient structure, rather than exclusively at the main planetary bow shock front itself. A detailed timeseries plot of the foreshock transient interval is shown in Extended Data Figure \ref{fig:foreshock_zoom}, while an illustration of the process is shown in Extended Data Figure 2.

Figure \ref{fig:2} presents the combined electron energy spectrum from the Juno/JADE (low-energy) and Juno/JEDI (high-energy) instruments during the most intense flux interval, providing a comprehensive overview from the eV range up to 1 MeV. To isolate the accelerated electron population for a direct comparison with theory, we subtract the ambient spectral signal, as shown in Figure \ref{fig:2} \textbf{(b)}. The energy spectrum from the foreshock transient (Figure \ref{fig:2} reveals a clear signal above the 3-sigma background level, derived from the red shaded interval in Figure \ref{fig:1}) across all energy bins for both instruments.  Notably, after ambient solar wind background subtraction (Figure \ref{fig:2}\textbf{(b)}), the energetic part of the electron spectrum is well-bounded by a power law with a spectral index of $P=-1.5$, yet the observed spectrum becomes softer at higher energies, tending towards $-2$, resulting in a slope of $P \approx -1.85 \pm 0.2$ . This is a key result, in agreement with recent findings from Earth's foreshock transients \citep{shi2025compound,raptis2025revealing,raptis2025multimission}. Crucially, it demonstrates for the first time that this efficient acceleration mechanism can extend to MeV energies around the Jovian bow shock environment. Finally, the spectrum of the adjacent bow shock crossing (blue line in Figure \ref{fig:2}) shows increased intensity up to tens of keV compared to the background solar wind. However, it lacks any acceleration above this energy, suggesting the energetic tail is present only within the foreshock transient observations.

\subsection*{From Planetary to Astrophysical Scales}

To generalize our findings, we rely on a key premise: \emph{that the most efficient particle acceleration in planetary shock environments occurs predominantly within large-scale foreshock transients} \cite{turner+18,wilson+16,liu+19,shi2025compound,raptis2025revealing}. In this paradigm, rather than being confined to acceleration strictly normal to the shock front as in classical DSA \cite{blandford1978particle}, particles are energized within these transients as the structures themselves propagate \textit{along} the shock front \cite{omidi2007formation,zhang2022dayside}. Crucially, the size of this acceleration region ($L$) is not an arbitrary local parameter but is intrinsically linked to the global system size, scaling with the shock's standoff distance ($S$). This scaling provides the critical physical scale ($L$) required by the Hillas criterion \citep{hillas1984origin}, thereby establishing a direct, empirically constrained relationship between a shock's global size and the maximum particle energy ($E_{\text{max}}$) it can produce. The wealth of \textit{in-situ} observations from our Solar System provides the unique opportunity to empirically determine this relationship, creating a framework that can be generalized to distant astrophysical shocks where only global parameters can be inferred.

Within this framework, we construct an empirical power-law scaling from planetary \textit{in-situ} observations that connects a shock's global size ($S$) to its acceleration region ($L$) (Figure \ref{fig:3}\textbf{(a)}). Applying the Hillas limit with this constrained scale ($L$), along with local shock parameters (see Methods), yields maximum particle energies (Figure \ref{fig:3}\textbf{(b)}) that show remarkable consistency with observations at Earth \cite{wilson+16,liu+19,raptis2025revealing}, Saturn \cite{masters+13}, and with the new Juno observations at Jupiter presented in this work, demonstrating the applicability of the Hillas limit within the Solar System scales \citep{oka2025maximum}. This successful validation at planetary scales provides the foundation to extrapolate to astrophysical shocks, though we emphasize that this necessarily involves assumptions that extend beyond direct observational constraints. We apply the scaling relationship to the protostellar jet HH\,211 and the supernova remnants SN\,1987A and SN\,1006 systems chosen for their high Alfvén Mach number ($M_A$) and non-relativistic shocks \cite{giuffrida2022supernova,ray2023outflows, araudo+21, lemoine-goumard+25}. Notably, SN\,1006 provides a critical test of our model's predictive power, as it is a paradigm for $\gamma$-ray bright remnants known to accelerate particles to 10s of TeV \citep{caprioli11}, enabling a bounded test for our model's predictions.

\subsection*{Discussion}
The presented Juno observations, together with earlier findings at Earth \citep{turner+18, liu+19,shi2025compound,raptis2025revealing} mark a shift in our understanding of particle acceleration at planetary bow shocks. We directly capture relativistic electrons energized not exclusively at the shock front but within its extended shock region, starting at the upstream foreshock, where a foreshock transient drives electron intensities an order of magnitude above those at the adjacent shock crossing. The transient’s immense scale, spanning several Jupiter radii, and its clean, power-law spectrum to MeV energies confirm that large-scale foreshock transients deliver ideal conditions for efficient acceleration to take place under strong scattering conditions. This insight compels us to revisit the classical DSA picture, expanding it to encompass acceleration along the extended shock region. Building on these results and all available \textit{in-situ} observations from our Solar System, we explored how the intrinsic link between shock geometry and foreshock dynamics governs maximum particle energies across planetary and astrophysical systems.

To generalize beyond Jupiter, we compiled foreshock and shock observations across the Solar System and established a clear scaling between the shock's standoff distance, $S$, and the size of its acceleration region, $L$ (Figure \ref{fig:3}a). At Earth ($M_A \sim4$) and Jupiter ($M_A\sim20$), foreshock disturbances span scales set by the upstream Mach number \citep{burkholder2025mach}. Extending this empirically-derived scaling law to protostellar jets (HH\,211) and supernova remnants (SN\,1987A, SN\,1006), which exhibit Mach numbers and global system scales orders of magnitude larger, predicts acceleration regions on the order of $10^8$–$10^{10}$ km. While such scales cannot be directly measured at astrophysical distances, the physical arguments supporting this extrapolation are detailed in the Methods section. This approach ultimately proposes a direct link between a collisionless shock's global geometry and the transient-driven acceleration that sets the maximum particle energy, $E_{\mathrm{max}}$. Using this model, we obtain that for an optimistic but statistically plausible scenario, systems like SN\,1987A could achieve maximum particle energies on the order of $\gtrapprox$ 10 TeV, while the predictions for SN\,1006 match the maximum energy of $\lesssim 100$ TeV inferred from the observations of $\gtrsim 10$ TeV $\gamma$-rays \citep{koyama1995evidence,cristofari2021cosmic,giuffrida2022supernova, lemoine-goumard+25}, supporting the presented framework (see Figure \ref{fig:3}(b)).

We must emphasize that this work provides a framework for bridging \textit{in-situ} planetary observations with large-scale astrophysical phenomena. The model's scaling law, which is the basis for this framework, is derived directly from decades of planetary data. The significance of this approach is underscored by the presented Juno observations, which show that foreshock transients spanning several planetary radii act as highly efficient particle accelerators, capable of generating clean power-law spectra up to MeV energies (Figure \ref{fig:2}). While this observational evidence is strong, the extrapolation to astrophysical shocks necessarily remains tentative (Figure \ref{fig:3}). Consequently, the presented framework represents an attempt to constrain the upper limits of particle acceleration through a unified, observationally driven approach. Furthermore, we should note that our model assumes that Bohm diffusion well describes the environment (i.e., that magnetic fluctuations are stronger than the background field, $dB/B_0 \gg 1$) and that sufficient time is available for electrons to get accelerated to the maximum obtainable energies. Consequently, the derived energy limits should be interpreted as robust, yet relatively conservative bounds. This approach was intentionally chosen for its simplicity, enabling direct predictions from our scaling law and fundamental principles. We acknowledge that more sophisticated models could potentially yield higher or more precise maximum energies. Such models can incorporate the complex three-dimensional structure of foreshock transients, which can create distinct scales for particle acceleration and trapping \cite{turner+18, shi2025compound}. However, such efforts are computationally demanding and necessitate precise \textit{a priori} knowledge of upstream conditions at a level of detail unavailable for distant astrophysical systems. The precise impact of these complex effects on energy spectra and acceleration timescales remains an open question and constitutes a promising avenue for future investigation.

\subsection*{Conclusions}
To summarize, in this work we present direct evidence of relativistic electrons upstream of Jupiter's bow shock, associated with a foreshock transient. We demonstrate that these shock-generated transients act as highly efficient particle accelerators, a process previously established at Earth and now shown for the first time at Jupiter. Our observations are in excellent agreement with predictions from shock acceleration operating within the spatial scales dictated by these transients under a strong scattering environment. Using these observations alongside historical data from other planetary environments, we extrapolate this scaling relationship to astrophysical objects, namely the protostellar jet HH\,211 and the supernova remnants SN\,1987A SN\,1006. Applying the known parameter space for these non-relativistic shocks shows that these fundamental processes can accelerate particles up to $\sim$10s of TeV, an energy range that may contribute to the observed electron cutoff in the cosmic ray spectrum \cite{aharonian2024high}. Most importantly, the predicted maximum energies for SN\,1006 are consistent with observations \citep{koyama1995evidence,cristofari2021cosmic,giuffrida2022supernova}, which provides direct support to our model. Building upon this framework, a critical next step is to evaluate the presented framework on other astrophysical objects (e.g., different supernova remnants, nova shocks \citep{diesing2023evidence}, ultrahot Jupiters \citep{cauley2019magnetic}, or jets from gamma-ray bursts \citep{lhaaso2023tera}) and determine the relative contributions of various astrophysical accelerators to the cosmic ray flux. These include not only non-relativistic collisionless shocks (as studied here) but also phenomena such as radiation belts \cite{turner2025universal}, massive star clusters \cite{aharonian2024very}, blazars \citep{liodakis2022polarized}, ultra-fast winds from active galactic nuclei \cite{ajello+21}, and binary star systems \cite{hess2024acceleration}. Such endeavors will require extended simulation and observational efforts in a cross-disciplinary manner.

\clearpage

\subsection*{Methods}
\noindent\textbf{Data}. Observations for this study are from NASA's Juno spacecraft \cite{bolton2017juno}. The energetic particle data are provided by the Jupiter Energetic Particle Detector Instrument (JEDI) \citep{mauk2017jupiter}, which measures ions and electrons from $\sim$30~keV to 1~MeV with an energy resolution of $\sim$20\%. JEDI consists of three identical sensor heads (JEDI90, JEDI180, and JEDI270) distributed around the spacecraft to optimize pitch angle coverage over a 160$^{\circ}$ $\times$ 12$^{\circ}$ field of view with an angular resolution of $\sim$18$^{\circ}$. The first two energy bins of JEDI used in this study are contaminated and are not included in the analysis, resulting in four energy bins covering $\sim$100~keV to 1~MeV, as shown in Figure \ref{fig:2}. Lower-energy ion and electron observations are obtained from the Jovian Auroral Distributions Experiment (JADE) \citep{mccomas2017jovian}.JADE comprises two electron sensors (JADE-E) and an ion sensor (JADE-I), both measuring ions with energy per charge from 10~eV/q to 46.5~keV/q across 64 energy channels and electrons with energy per charge from  30~eV/q to 32~keV /q, with a time resolution that is mode dependent and corresponds to $\sim$2~mins in the presented event. Magnetic field vector data are sourced from the Magnetic Field Investigation (MAG) instrument \citep{connerney2017juno}, which utilizes two fluxgate magnetometers to provide measurements with a temporal resolution of 1~s. All data are presented in the Jupiter Solar Orbital (JSO) coordinate system, a Jupiter-centered frame where the X-axis points to the Sun, the Y-axis is in the anti-direction of Jupiter's orbital motion, and the Z-axis completes the right-handed system \citep{bagenal2017magnetospheric}. \\

\begin{figure*}[ht]
    \centering
{\includegraphics[width=1.5\columnwidth]{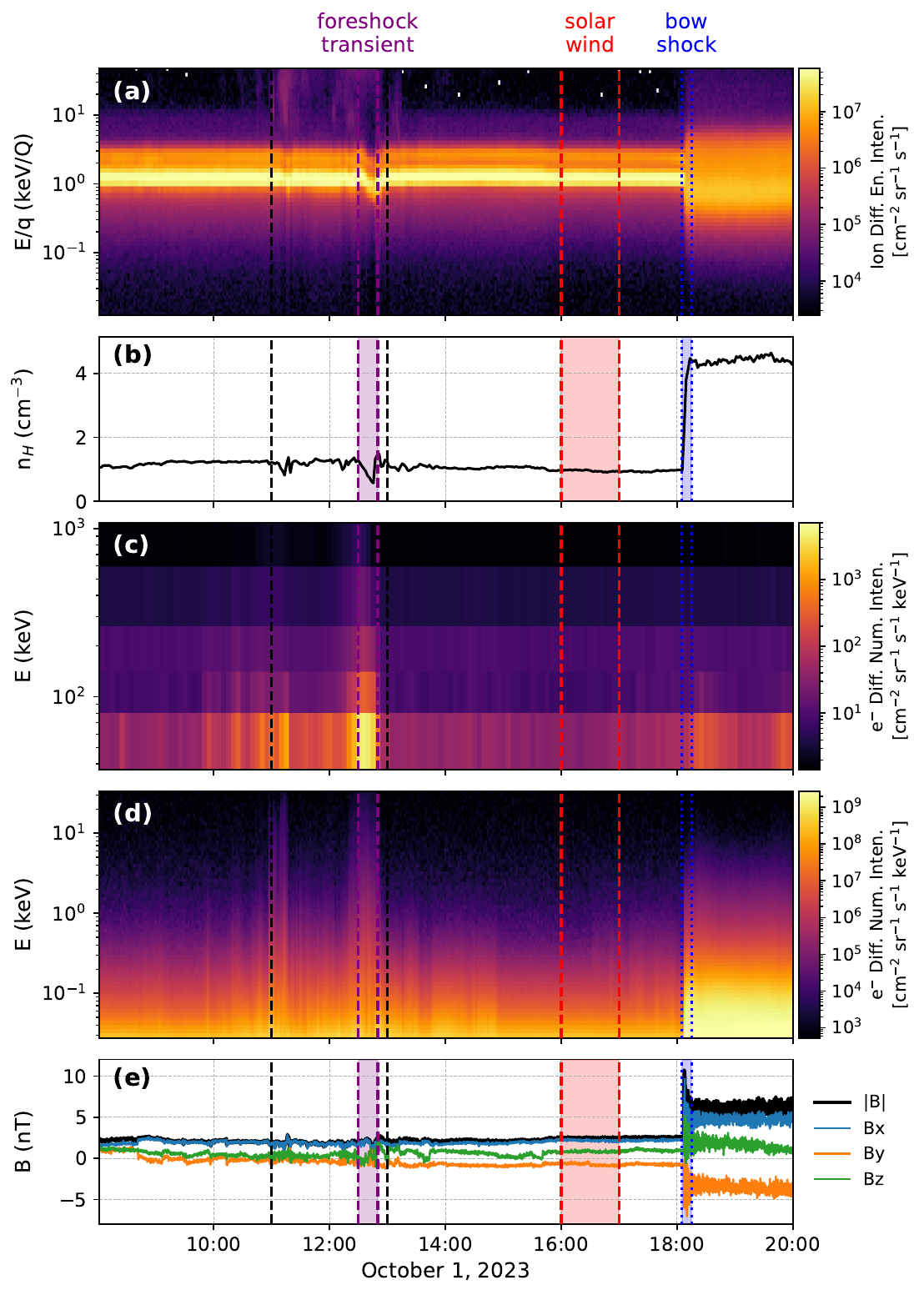}}\caption{\textbf{In-situ observations of the foreshock transient and bow shock crossing at Jupiter.} Overview of Juno plasma and magnetic field observations on 1 October 2023 between 08:00 and 20:00 UTC. 
\textbf{(a)} Ion energy spectrogram from the JADE instrument. 
\textbf{(b)} Proton number density ($n_{\mathrm{H}}$) derived from JADE (cm$^{-3}$). 
\textbf{(c)} High-energy electron spectrogram from the JEDI instrument. 
\textbf{(d)} Low-energy electron spectrogram from JADE. 
\textbf{(e)} Magnetic field components and magnitude from the MAG instrument. 
The interval containing foreshock transients (approx. 11:00--13:00 UTC) is delimited by vertical black dashed lines. The most energetic transient event is highlighted by the purple shaded region (approx. 12:30--12:50 UTC); this interval corresponds to a strong signal intensity exceeding ambient levels across all energy channels in the high-energy electron spectrum (panel \textbf{c}).  For comparison, the planetary bow shock crossing (18:05--18:15 UTC) is indicated by blue dashed vertical lines and shading across all panels, and the ambient solar wind conditions are highlighted by the red shaded area. A detailed view of the transient interval is provided in Extended Data Figure~\ref{fig:foreshock_zoom}. \label{fig:1}}
\end{figure*}

\begin{figure*}[ht]
    \centering
{\includegraphics[width=1\textwidth]{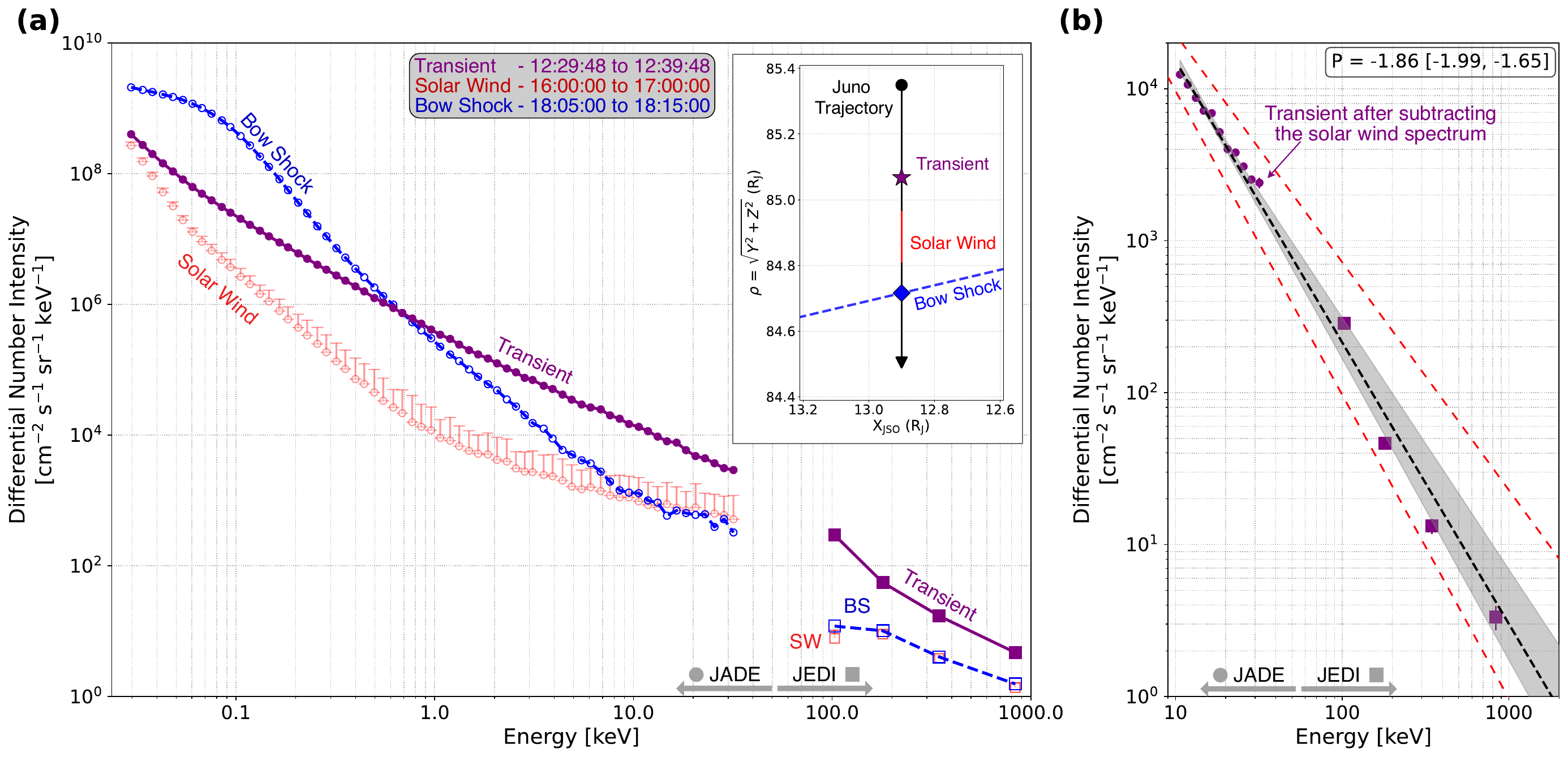}}\caption{\textbf{Spectral evidence of efficient electron acceleration within the foreshock transient.} 
Combined differential electron number intensity spectra from the Juno spacecraft on October 1, 2023, utilizing observations from the JADE (circles) and JEDI (squares) instruments.  \textbf{(a)} Three distinct plasma environments are compared corresponding to the shaded regions in Figure~\ref{fig:1}. The primary foreshock transient event is shown in purple, representing an average over the period of peak intensity. For context, an average spectrum from the nearby bow shock crossing (18:05--18:15 UTC) is shown in blue (dashed lines), and a quiet upstream solar wind interval (16:00--17:00 UTC) is shown in red. The solar wind spectrum (hollow markers) serves as the background level, with upward error bars indicating the 3$\sigma$ (99\%) statistical variability. The two lowest-energy JEDI channels are excluded due to potential contamination.  \textbf{(b)} The solar wind/background-subtracted spectrum for the transient (purple), focusing on the high-energy tail ($>10$~keV). A fitted power-law index ($\propto E^{P}$) is shown with its 95\% confidence interval determined via bootstrap analysis (see Methods). Two reference power-laws with spectral indices of $P = -1.5$ and $P = -2.0$, representing theoretical DSA limits for non-relativistic and relativistic particles respectively, are overlaid (black dashed lines). The inset in panel (\textbf{a}) shows the trajectory of Juno with respect to the Jovian bow shock in JSO coordinates along with approximate location of each region (see Methods). \label{fig:2}}
\end{figure*}

\noindent\textbf{Data post-processing and density calculations}. The raw instrument data were processed to generate the products used in this analysis. The JEDI energy-time spectrograms (Figure~\ref{fig:1}\textbf{c}) were created by averaging data from all three sensors and all look directions. During the observation period, the instrument operated in a low-resolution mode, binning counts into six logarithmically spaced energy channels from $\sim$30~keV to 1~MeV and into 300~s time bins. The count rates associated with the transient event, ranging from $\sim$20 to 60 counts per second, are considered statistically significant. The electron energy efficiency correction detailed in \cite{mauk2018diverse} was applied, although its effect is minimal in the low-radiation environment near Jupiter's magnetospheric boundary. For JADE, proton densities were derived from JADE-I data using a numerical integration method on SPECIES=3 data \cite[e.g.][]{wilson:15a}. While JADE-I is not optimized for solar wind measurements \cite{wilson:18a}, this method has been shown to be consistent with forward-modeled Maxwellian fits for similar events \cite{valek2017hot}. The omnidirectional differential number intensities for JADE-E were calculated by averaging the observed intensities over 48 look directions, which are binned onboard in the instrument's low rate science (LRS) mode \cite{mccomas2017jovian}.

\noindent\textbf{Bow Shock \& Foreshock Transient Characterization}. 

In Extended Data Figure~\ref{fig:foreshock_zoom} a zoomed-in timeseries of the foreshock transient interval (11:30--13:30 UTC) is shown. Energetic particle intensification and plasma density depletion begin at $\sim$12:30 UTC, with a localized compression marking the structure's trailing edge at $\sim$12:50 UTC, typical features of foreshock transients \citep{turner+18,zhang2022dayside,kajdic2024transient,raptis2025revealing,kajdivc2026different}. 

To better characterize the global environment during this encounter, we use the local magnetic field conditions and the shock normal vector estimated by \citet{joy2002probabilistic} model. Using this, we obtain a normal vector of $[0.77, 0.45, -0.44]$, consistent with the duskward Juno location. The orientation of the magnetic field with respect to this normal is shown in Extended Data Figure \ref{fig:foreshock_zoom}\textbf{(e)}, suggesting that the shock orientation transitions from an oblique/quasi-parallel to a quasi-perpendicular one. Specifically, during the formation and observation of the transient itself, the orientation becomes even more quasi-parallel. Such shock geometry (with $\theta_{Bn} \lesssim 60^{\circ}$) is expected to produce significant populations of foreshock suprathermal particles  \citep{karlsson2021, koller2024, svenningsson2025classifying} associated with the formation of foreshock transients \citep{turner+18,zhang2022dayside,kajdic2024transient,raptis2025revealing}.

Particle data further support this interpretation. The presence of diffuse, isotropic suprathermal ions and electrons indicates that the spacecraft is residing within the foreshock region \citep{balogh+13}. Specifically, the pitch angle distributions (PADs) of ions and especially electrons reveal a clear isotropic population of accelerated particles. These PADs demonstrate that particles are distributed across all pitch angles, a signature of well-scattered populations within the foreshock. This is in agreement with characteristics of accelerated electrons observed during foreshock transients at Earth \citep[e.g.,][]{liu2019relativistic, shi2025compound, raptis2025revealing}. An illustration of the environment and associated transient is shown in Extended Data Figure 2.

Focusing on the foreshock transient (12:30 - 12:50 UT), the electron PAD signature reveals a progression as the transient passes through the spacecraft. This signature suggests that particles are accelerated in the approaching region, peaking within the transient and ceasing as the spacecraft exits the structure and the field rotates to a quasi-perpendicular regime after 12:50 UT. This strongly supports a local acceleration mechanism since if the source was external, energetic electrons would be observable over wider intervals. Instead, their strict localization to the transient structure implies they are generated \textit{in-situ} rather than being remote-sensed. Regarding the broader spatial context, based on spacecraft speed ($\sim 4$ km/s) and the interval duration, we estimate that Juno was residing approximately $\sim 1 R_J$ upstream of the bow shock (see inset of Figure \ref{fig:2}). This serves as an approximate estimate, as the bow shock at planetary flanks can change location rapidly. This estimate is consistent with observations at Earth, where transients are observed at around $\sim 1-4 R_E$ \citep[e.g.,][]{chu2017themis, shi2025compound,turc2025interplay}.

To determine the exact geometry and scale of the observed foreshock transient, we first established its orientation using Minimum Variance Analysis (MVA) on the magnetic field vector data in the JSO coordinate system \citep{sonnerup1998minimum}. This technique identifies the principal axes of the magnetic field's variance by finding the eigenvalues ($\lambda_{\text{max}} \ge \lambda_{\text{int}} \ge \lambda_{\text{min}}$) and corresponding eigenvectors of the magnetic field's covariance matrix over the interval containing the transient crossing. The eigenvector associated with the minimum eigenvalue ($\mathbf{n}_{\text{MVA}}$) is interpreted as the normal direction to the transient's boundary, assuming a quasi-planar structure. The validity of this normal was confirmed by ensuring a large ratio of the intermediate to minimum eigenvalues ($\lambda_{\text{int}}/\lambda_{\text{min}} \gg 1$). With the boundary normal established, we then estimated the transient's scale size, $L$, along this direction using the single-spacecraft timing method. The scale is calculated as $L = |\mathbf{v}_{\text{sw}} \cdot \mathbf{n}_{\text{MVA}}| \times \Delta t$, where $\mathbf{v}_{\text{sw}}$ is the upstream solar wind velocity and $\Delta t$ is the measured duration of the spacecraft's passage through the structure. Finally, the convection electric field $-\textbf{V} \times \textbf{B}$ points towards the transient sheet, which allows particles to concentrate and form the observed transient. The overall methodological approach we followed is a standardized process typically done when single spacecraft in-situ observations are available \cite{valek2017hot,turner+18,liu+19,raptis2025revealing}. Specifically, for our case, we used a typical upstream solar wind velocity of $\mathbf{v}_{\text{sw}} = [400, 0, 0]$ km/s in JSO coordinates which is in agreement with estimations of velocity during that interval, and calculated the scale as $L = |\mathbf{v}_{\text{sw}} \cdot \mathbf{n}_{\text{MVA}}| \times \Delta t$, where $\Delta t$ was taken as a 15-minute duration of the spacecraft's passage during the transient event. It should be noted that this 15-min interval, while relatively conservative, provides a realistic range of values for the spatial scale analysis (described below). The outcome from this analysis is summarized in Extended Data Table \ref{tab:mva}.

Finally, a power-law fitted to the energetic tail of the JADE and JEDI data ($\geq$ 10 keV) during the foreshock transient results (Figure \ref{fig:2}\textbf{(b)}) in a spectral index of $P \approx -1.85 \pm 0.2$ with the exact 95\% confidence interval being determined using a non-parametric bootstrap analysis with 1000 iterations \citep{davison1997bootstrap}. This obtained value suggests an acceleration process with a signature and efficiency similar to that of DSA. The obtained index is well-bounded by the canonical DSA limit of $P=-1.5$, a feature of efficient acceleration, and is also consistent with the expected spectral softening from $-1.5$ (non-relativistic) toward $-2$ for electrons at relativistic energies at $\gtrsim 1$~MeV, as they are above the electron rest mass energy \citep{haggerty2019dhybridr}.

\noindent\textbf{Spatial Scales \& Energy Limits}.
The maximum energy attainable by a charged particle is fundamentally constrained by the physical properties of the accelerating environment. This limit is known as the Hillas criterion ~\cite{hillas1984origin}, which relates the maximum particle energy to the available potential drop across the system. For a characteristic magnetic field $B$ and flow velocity $V$, the induced motional electric field creates a potential difference across a scale $L$ that ultimately limits the maximum attainable energy of a particle, with charge $q$, to $E_{\text{max}} = q B L V$.

In the specific context of diffusive shock acceleration, this limit can be expressed as a confinement condition requiring that the particle's upstream diffusion length, $L_d$, remains comparable to or smaller than the system size $L$ \citep{oka2025maximum}. The diffusion length ($L_d$) can be estimated through the expression $L_d \approx D/V_{\text{sh}}$, where $D$ is the spatial diffusion coefficient for the maximum energy, and $V_{\text{sh}}$ is the velocity of the shock. For strong scattering, as is often assumed in the foreshock regions of planetary bow shocks~\cite{caprioli2014simulations,raptis2025revealing}, the scattering approaches the Bohm limit, where the diffusion coefficient is $D \approx \frac{1}{3} v r_{\text{g}}$, with $v$ being the particle's relativistic velocity and $r_{\text{g}}$ its gyroradius. By equating the diffusion length to the system size ($L \approx L_d$), we recover the velocity dependence inherent in the Hillas criterion: $L \approx \frac{1}{3} \frac{v}{V_{\text{sh}}} r_{\text{g}}$.

To derive a quantitative expression for the maximum energy from this relationship, we express the particle's velocity $v$ and gyroradius $r_{\text{g}} = p/(qB)$ in terms of its total energy $E_{\text{total}} = E_{\text{max}} + m c^2$, where $p$ is the particle's momentum, $q$ is the particle charge, and $B$ is the magnetic field magnitude. The relativistic relations $p = \gamma m v$ and $E_{\text{total}}^2 = (p c)^2 + (m c^2)^2$ imply $p = \sqrt{E_{\text{total}}^2-(m c^2)^2}/c$ and $v = p c^2/E_{\text{total}}$. Substituting these into the confinement condition gives

\begin{equation}
L = \frac{1}{3}\frac{1}{V_{\text{sh}}}\frac{E_{\text{total}}^2-(m c^2)^2}{E_{\text{total}}\,q B},
\end{equation}

which leads to the quadratic equation for the particle's total energy,
\begin{equation}
E_{\text{total}}^2 - (3 q B L V_{\text{sh}}) E_{\text{total}} - (m c^2)^2 = 0.
\end{equation}

Solving this equation for the positive energy root provides the exact solution for the maximum total energy that a size-limited shock acceleration region can produce:
\begin{equation}
    E_{\text{max, total}} = \frac{1}{2} \left[ A + \sqrt{A^2 + 4(m c^2)^2} \right],
    \label{eq:emax_solution}
\end{equation}
where the term $A = 3qBLV_{\text{sh}}$ describes the properties of the accelerator. The maximum kinetic energy is then found by subtracting the particle's rest mass energy, $E_{\text{max}} = E_{\text{max, total}} - m c^2$. In the ultrarelativistic limit ($v \to c$ and $E_{\text{total}} \gg m c^2$), this relation reduces to the simple linear form $E_{\text{max}} \simeq \alpha L$, with $\alpha \simeq 3 q B V_{\text{sh}}$.

The calculation of energy limits via Equation~\ref{eq:emax_solution} requires three parameters: the local upstream magnetic field strength ($B$), the shock velocity ($V_{\text{sh}}$), and the characteristic system size ($L$). In this study, we use the upstream magnetic field for $B$ and the relative velocity between the transient and the primary shock for $V_{\text{sh}}$. The acceleration region size ($L$) is described by the spatial extent of the transient, which is adequately equated to the precursor/foreshock region.

\begin{figure*}[ht]
    \centering
{\includegraphics[width=1.5\columnwidth]{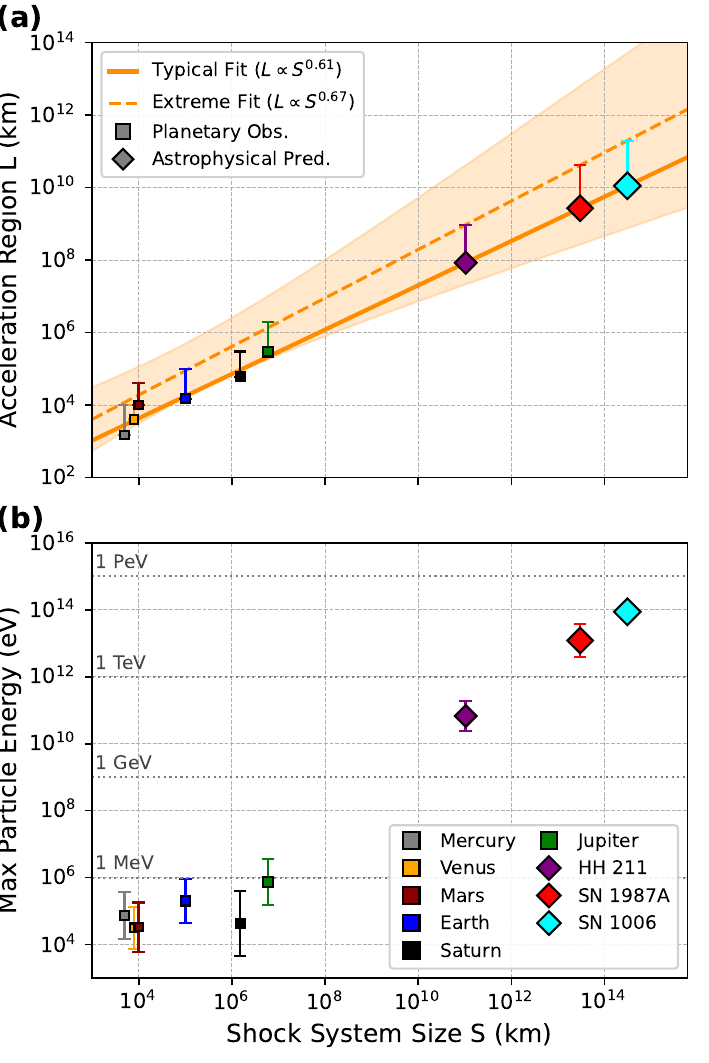}}\caption{\textbf{Scaling analysis and maximum particle energy for planetary and astrophysical shocks.} 
\textbf{(a)} Relationship between shock system scale ($S$) and the acceleration region size ($L$). Squares represent observed data for six Solar System planets; solid and dashed orange lines show power-law fits for typical ($L_\text{typ}$) and maximum ($L_\text{ext}$) observed sizes, respectively. The yellow shaded area indicates the 95\% prediction interval for the extreme fit. For planetary data, upward error bars span from typical to maximum observed sizes. For astrophysical systems (diamonds; HH\,211, SN\,1987A, SN\,1006), markers indicate predicted sizes with error bars extending to the predicted maximum.
\textbf{(b)} Predicted maximum particle energy as a function of $S$. Planetary energy ranges are calculated from observed maximum $L$; astrophysical energy ranges are derived from the upper 95\% prediction interval of the extreme fit in panel \textbf{a}. Marker sizes scale with maximum predicted energy. Model predictions align with observational evidence: MeV-scale energies at Earth \cite{wilson+16,liu+19,raptis2025revealing}; Cassini energetic electron events at Saturn \cite{masters+13}; and the MeV Juno measurements at Jupiter reported here. Predicted energies for SN\,1006 ($\lesssim$100~TeV) are consistent with X-ray observations \citep{koyama1995evidence,cristofari2021cosmic,giuffrida2022supernova}.\label{fig:3}}
\end{figure*}

In order to model the relationship between the acceleration region size ($L$) and the characteristic system size ($S$) as shown in Figure \ref{fig:3}, we assumed a power-law dependency of the form $L = k \cdot S^m$ \citep{valek2017hot}. Two separate power-law models based on planetary observations are developed: a 'Typical' model and an 'Extreme' model. For the typical model, we used each planet's standoff distance as the system size ($S$) and its typical observed acceleration region size as the associated value for $L_\text{typ}$. For the extreme model, we used the same standoff distances ($S$) but paired them with the maximum observed acceleration region sizes ($L_\text{ext}$). We performed a linear fit for each model in log-log space using Ordinary Least Squares (OLS) as implemented by Python's \texttt{statsmodels} (v0.14.4) library. The resulting fits are shown in Figure \ref{fig:3}(\textbf{a}). 

The extension from planetary to astrophysical scales follows three points of reasoning: (1) We establish empirically that the acceleration region size ($L$) scales systematically with the global shock size ($S$) across planetary environments, where \textit{in-situ} observations confirm that large-scale foreshock transients are the primary acceleration sites. (2) We apply the Hillas criterion to relate this acceleration scale ($L$) to the maximum particle energy ($E_{\text{max}}$), a relationship validated through the presented Juno observations, previous research, and recently shown to be applicable at planetary scales \cite{raptis2025revealing,oka2025maximum}. (3) We combine these scaling relations under the premise that foreshock transient-driven acceleration operates universally across collisionless shocks, independent of whether the system is a planetary bow shock, protostellar jet, or supernova remnant. This final step represents an extrapolation beyond what is testable with \textit{in-situ} experimentation and relies on theoretical expectations regarding the physics of collisionless shocks in different astrophysical contexts, further discussed below. To model the maximum particle energies for the planetary systems shown in Figure \ref{fig:3}\textbf{(b)}, we set the acceleration size ($L$) to the maximum observed value ($L_\text{ext}$). For the astrophysical objects, where direct observations of $L$ are unavailable, we used our extreme fit model to estimate a value. Specifically, we calculated the upper boundary of the 95\% prediction interval for a new observation at the object's system size ($S$). This interval accounts for both the uncertainty in the fitted model and the inherent variability in the data. The resulting energy range for each object, therefore, reflects the uncertainty propagated from its local shock speed and magnetic field parameters \citep{heskes1996practical}. This approach provides an estimate for the maximum achievable energy that is constrained by direct observation for the planets and by a robust statistical extrapolation for the astrophysical shocks.

\noindent\textbf{Physical Justification for Astrophysical Applicability} \\

The extension of the planetary-derived scaling to astrophysical environments necessarily involves an extrapolation beyond verifiable limits, since \textit{in-situ} measurements of foreshock localized processes at kiloparsec distances are not feasible for the foreseeable future. However, several physical arguments support this extrapolation as a reasonable theoretical expectation, grounded in our understanding of collisionless shock physics and the properties of astrophysical environments.

First, the astrophysical shocks we consider (the protostellar jet HH\,211 and the supernova remnants SN\,1987A and SN\,1006) represent curved, collisionless shocks, known from numerical simulations and indirect observational evidence to exhibit significant foreshock regions in their quasi-parallel geometries \citep{caprioli2014simulations,giuffrida2022supernova}. The curved geometry of these shocks ensures that quasi-parallel configurations are naturally present across substantial portions of the shock surface, similarly to planetary bow shocks.

Second, while the predicted acceleration region scales of $10^8$–$10^{10}$ km for these astrophysical systems cannot be directly resolved, our estimates represent conservative lower bounds. These values are consistent with independent estimates of foreshock sizes \citep{laming2014electron,katsuda2016spatially}. The consistency between our extrapolated predictions and these observational constraints provides support for the validity of our scaling approach, even in the absence of direct spatial resolution of the acceleration regions themselves.

Third, the formation of large-scale foreshock transient can arise spontaneously through plasma instabilities and wave-particle interactions, while transient formation is also facilitated by large-scale discontinuities in the upstream medium \citep{zhang2022dayside}. Such variable upstream media are an expected feature of astrophysical quasi-parallel shock environments. The turbulent interstellar medium contains magnetized filaments and structures extending to parsec scales \citep{dickey2022structure,ntormousi2024strong,beattie2025spectrum}. Furthermore, supernova shock waves are expected to interact with complex circumstellar structures created by the progenitor star itself. These include stellar wind-blown bubbles and previously ejected dense shells of material, which can extend to parsec scales \citep{martizzi2015supernova,moriya2017immediate,bykov2018cosmic}. When the expanding supernova shock encounters these pre-existing structures, it can generate large-scale magnetic field discontinuities. These encounters provide ideal conditions for seeding transient phenomena and driving particle acceleration through transient processes. Finally, the very high shock speeds observed at supernova remnants allow Alfvénic Mach numbers ($M_A$) to reach values on the order of $10^{2-3}$, causing particularly strong foreshock regions upstream of their quasi-parallel geometries that are highly favorable for the formation and persistence of large-scale foreshock structures. We note, however, that the maximum extent of these structures may be regulated by the coherence length of the upstream magnetic field ($L_B$). For remnants in the Galactic disk (e.g., SN\,1572) where the shock radius can exceed $L_B$, the acceleration region might be affected by the coherence scale, possibly creating a plateau in the acceleration scale length. This stands in contrast to high-latitude systems like SN\,1006 or young SRNs like SN\;1987A where $L_B > S$. Overall, the interplay between tangled fields and foreshock development in the regime where $S > L_B$ remains an open question for future investigation.

While these arguments establish the physical plausibility of extending our planetary framework to astrophysical scales, we emphasize that this extrapolation remains tentative in the absence of direct observational confirmation. Nevertheless, the internal consistency of our framework, validated at planetary scales and yielding predictions for SN\,1006 that match observed maximum energies of $\sim$100 TeV, provides encouraging support for the underlying physical picture.

\noindent\textbf{Parameters for Solar System Planets}\\

To apply our acceleration model, we first defined the physical parameter space for each environment. This space consists of the system's characteristic size ($S$), the acceleration region scale size ($L$), the shock speed ($V_{\rm sh}$), and the upstream magnetic field strength ($B$). For the planetary environments, the system size $S$ is the standoff distance of the bow shock, and $L$ is the typical scale of a foreshock transient. These values were adopted from established literature \citep{uritsky2014active, valek2017hot}, with the dataset for Jupiter supplemented by the event presented in this work. Minor refinements to the values have been made based on the most recent standoff distance statistics and observations from each planetary environment \citep{winslow2013mercury,sulaiman2016characterization,gruesbeck2018three,xu2024closed,rutala2025new}. A full range for the shock speed, $V_{\rm sh}$, was selected for all environments to account for the variety of dynamic conditions observed at interplanetary shocks. This range is based on the typical relative speeds between the solar wind plasma and transient compressive structures, as documented in several previous works, with the upper limit essentially describing typical solar wind speed \citep{valek2017hot, turner+18, turner2021direct, raptis2025revealing}. Finally, the range for the upstream magnetic field, $B$, at each planet was estimated using the Parker spiral model, which describes the evolution of the heliospheric magnetic field strength with increasing distance from the Sun \citep{owens2013heliospheric}.

\noindent\textbf{Parameters for HH\,211}\\

HH\,211 lies at approximately 1000 light years away and drives a narrow bipolar jet with an associated bow shock. James Webb Space Telescope (JWST) measurements showed speeds of about 80–100\,km/s (Figure~5 in Ray et\,al.\ 2023) \cite{ray2023outflows}.  Polarimetric ALMA/SMA observations have shown envelope magnetic fields of 40–100\,$\mu$G (4–10\,nT) within $\sim$700\,AU \cite{lee2014bfield,lee2018unveiling}.  The projected separation from the protostar to the bow shock is $\sim$ 1,000\,AU (Figure~1 in Ray et al.\ 2023 \cite{ray2023outflows}), which we take as the effective standoff distance. To account for variability, we took 700\,AU as the system size ($S$), and a shock speed between 50 and 150\,km/s based on the observed outer shock. The relatively cold environment upstream of these propagating jets allows the local Alfvén Mach number ($M_A$) to be relatively high, subsequently causing the formation of a strong foreshock precursor. 

\noindent\textbf{Parameters for SN\,1987A}\\

SN\,1987A in the Large Magellanic Cloud has been extensively monitored through radio and X-ray observations. During the interaction with the dense equatorial ring, the forward shock decelerated to around 2300~km/s, later re-accelerating to 3500–3600~km/s \cite{manchester2005imaging,gaensler2007fifteen,zanardo2013high}; for our analysis, we used a conservative range between 2000 and 4000 km/s. For the upstream interstellar magnetic field, we expect values on the order of 1 to 5~$\mu$G (0.1–0.5~nT) \cite{berezhko2000cosmic,berezhko2006sn1987a}. Finally, for an equivalence of a standoff distance of the expanding shock (or arc), we used the radius of the blast wave of 0.1~pc, resulting in an approximately 200000 AU system size $(S)$.

\noindent\textbf{Parameters for SN\,1006}\\
SN\,1006 is a young, shell-type supernova remnant that provides compelling evidence for efficient particle acceleration to very high energies,  similar to other historical remnants such as Tycho \citep{morlino+12}, Cas A \citep{cao+25casa}, and RX J1713.7--3946 \citep{RXJ1713HESS}. Its shock velocity has been well-constrained by observations of its expansion, with estimates typically placing it in the range of 3500 to 4500~km/s. 
The strength of the upstream ambient magnetic field values is taken to be between 1 and 2~$\mu$G (0.1--0.2~nT). The remnant's system size is approximately 9--10~parsecs, which translates to a system size $(S)$ of roughly 2~$\times 10^6$~AU. A unique feature of SN\,1006 is the strong observational evidence, derived from its X-ray synchrotron and TeV emission, that particles are being accelerated to energies on the order of 100~TeV within its shocks \citep{koyama1995evidence,giuffrida2022supernova, lemoine-goumard+25}. This makes SN\,1006 an ideal test case for evaluating acceleration frameworks and provides a direct benchmark for our model's predictions.

The very high speeds observed at SN shocks allow Alfvénic Mach numbers ($M_A$) to reach values on the order of $10^{3-4}$ causing a particularly strong foreshock upstream of their quasi-parallel geometry. This parameter range estimation is difficult to constrain since expanding SN shocks change during their lifetime. However, the parameter space above provides a reasonable order of magnitude estimate and uncertainty range for the maximum obtainable particle energy. The parameters for the planetary environments that were used for the fitting are shown in Extended Data Table \ref{tab:planet-scales}, while all parameters used for our generalized maximum energy model are summarized in Extended Data Table \ref{tab:scenario-params}. It should be noted that the obtained shock speed range for each planetary environment is predominantly driven by the relative speed of the solar wind with respect to the shock, while for astrophysical objects, it is primarily dictated by the outward shock expansion to the relatively stable interstellar medium. Finally, although the upstream magnetic field values used in this study may be elevated by compression effects within the foreshock/precursor region, the acceleration regions themselves are characterized by local magnetic depressions. Consequently, the magnetic field within these transient structures is expected to be significantly weaker than in the surrounding environment.

\noindent\textbf{Data and code availability}. The JADE version 04 data from the Planetary Data System (PDS) data set JNO‐J/SW‐JAD‐3‐CALIBRATED‐V1.0 \cite{allegrini2022juno} was used in this study. The calibrated spacecraft-corrected magnetic field vector measurements (MAG) used in this work were similarly obtained by the NASA Planetary Data System. JEDI data are also available from the Planetary Plasma Interactions Node of NASA’s Planetary Data System (\url{https://pds-ppi.igpp.ucla.edu/collection/JNO-J-JED-2-EDR-V1.0}).  The datasets for this study are available in the source data of the corresponding figures and are also provided in the Methods section. Requests for additional materials should be addressed to S. Raptis. All Figures were plotted using Python (v3.12.5) and \texttt{matplotlib} library (v3.9.2) Source data are provided with this paper along with all information available to reproduce the analysis and figures. One can access the version of the codes used along with instructions on how to reproduce each figure and table of our work on the associated repository \url{https://github.com/SavvasRaptis/jupiter-bowshock-electron-acceleration}, also attached as supplementary material to this manuscript. \\

\clearpage
\noindent\emph{References}

\bibliography{bib.bib}

\clearpage
\noindent\emph{Acknowledgments}

 SR acknowledges funding from the Johns Hopkins University Applied Physics Laboratory independent R\&D fund. SR acknowledges Eirini Batziou, Florian Driessen, Ahmad Lalti and Martin Lindberg for useful discussions. SR also acknowledges the International Space Sciences Institute (ISSI) team 465: “Foreshocks Across The Heliosphere: System Specific Or Universal Physical Processes?”, team 555: "Impact of Upstream Mesoscale Transients on the Near-Earth Environment", and the NSF GEM Focus Group "Multiscale Dayside Transients and their Effect on Earth's Magnetosphere". DLT is thankful for support from NSF and NASA research grants (NSF grant \#2225463; NASA grant 80NSSC24K0173). JRS acknowledges NFDAP Grant 80NSSC23K0665. Finally, we acknowledge the entire Juno team and the instrument PIs for data access and support.\\

\noindent\emph{Author contributions}\\
Conceptualization:  SR, DLT \\
Methodology: SR, DLT, DC, GC, JRS\\
Investigation: SR, DLT, DC, GC, CCH, JRS\\
Visualization: SR, DLT, JRS \\
Funding acquisition: SR, DLT, DC, GC, CCH, JRS\\
Writing – original draft: SR \\
Writing – review \& editing: SR, DLT, DC, GC, CCH, JRS \\

\noindent\emph{Competing interests}
The authors declare no competing interests.

\renewcommand{\tablename}{\textbf{Table.}}
\renewcommand{\figurename}{\textbf{Fig.}}

\clearpage

\renewcommand{\tablename}{\textbf{Extended Data Table}}
\renewcommand{\figurename}{\textbf{Extended Data Fig. }}
\setcounter{figure}{0}

\begin{figure*}[ht]
    \centering
{\includegraphics[width=1.4\columnwidth]{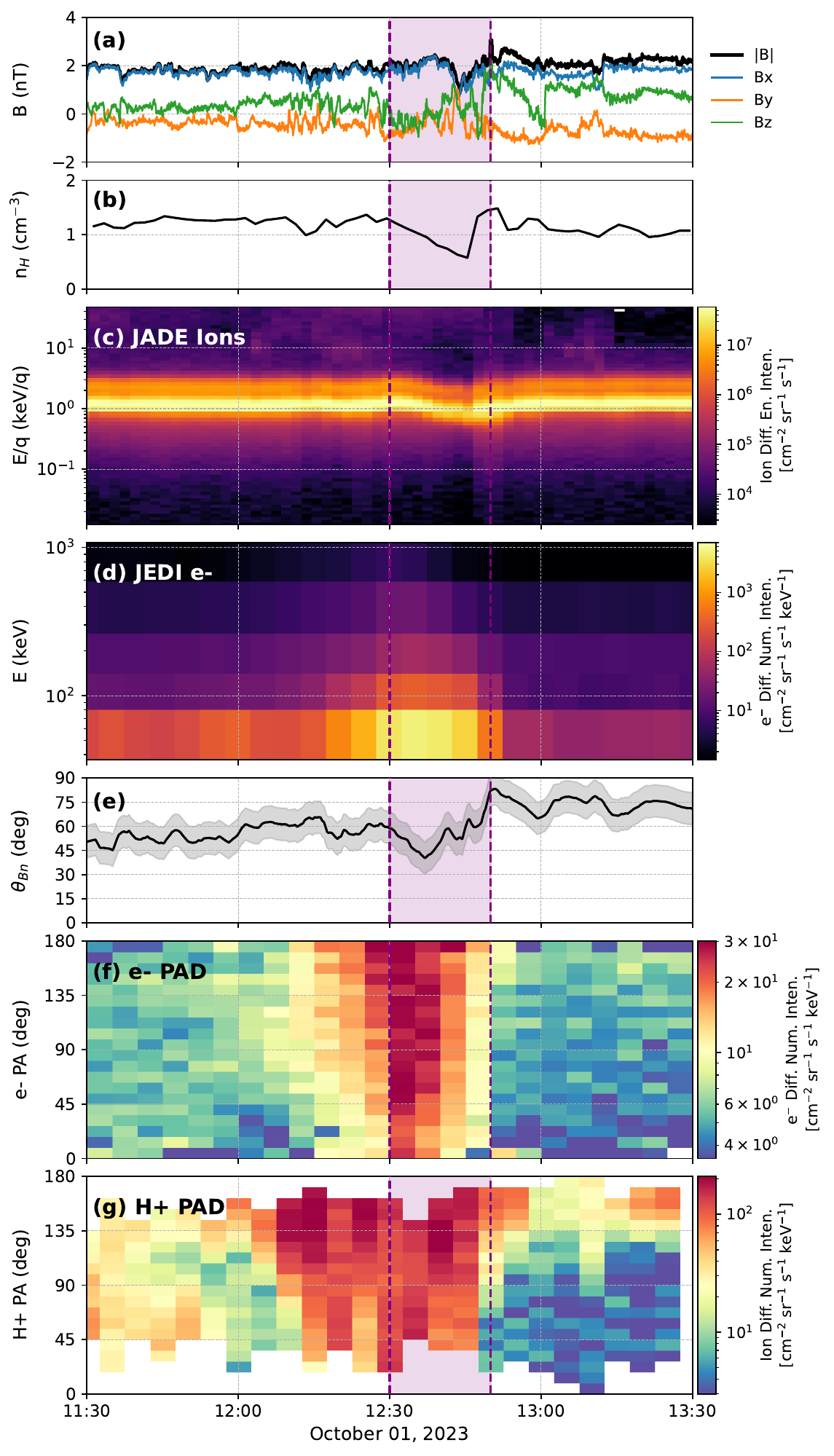}}\caption{\textbf{Detailed observations of the foreshock transient event.} measurements are shown for the transient and the associated adjacent upstream region on October 1, 2023, between 11:30 and 13:30 UTC. 
    \textbf{(a)} Magnetic field components and magnitude derived from the MAG instrument in nanotesla (nT). 
    \textbf{(b)} Proton number density ($n_H$) derived from JADE in cm$^{-3}$. 
    \textbf{(c)} Spectrogram of ion data from JADE in units of differential energy intensity. 
    \textbf{(d)} Spectrogram of high-energy electron data from JEDI in differential flux units. 
    \textbf{(e)} The angle between the magnetic field and the bow shock normal ($\theta_{Bn}$), with associated uncertainty bounds of $\pm5$ degrees. 
    \textbf{(f)} Energy-averaged electron pitch angle distribution from JEDI averaged between $\sim$100 keV and 1 MeV energies. \textbf{(g)} Energy-averaged proton pitch angle distribution from JEDI averaged between $\sim$30 keV and 1 MeV energies. The purple shaded region between 12:30 and 12:50 UTC highlights the main interval of the foreshock transient.\label{fig:foreshock_zoom}}
\end{figure*}

\begin{figure*}[ht]
    \centering
{\includegraphics[width=2\columnwidth]{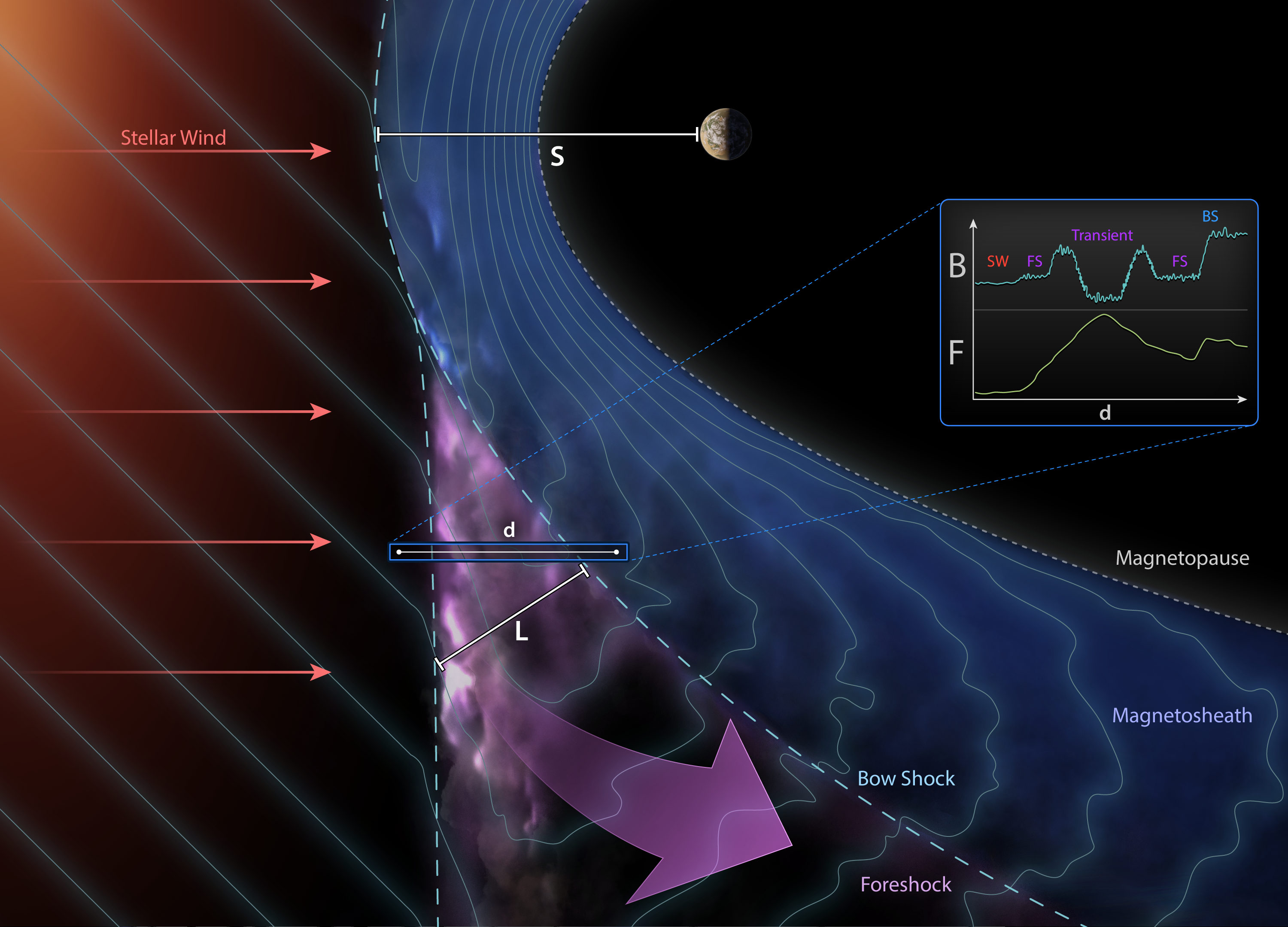}}\caption{\textbf{Schematic representation of efficient particle acceleration within a foreshock transient.} 
The illustration depicts the formation of a large-scale foreshock transient driven by a magnetic field discontinuity interacting with the planetary foreshock. The transient creates an extended region of turbulent interaction upstream of the main planetary bow shock. Note that for illustrative purposes, the transient scale length ($L$) is depicted as comparable to the global system scale ($S$), although as indicated by our analysis (See Figure \ref{fig:3}) for giant planetary magnetospheres (e.g., Jupiter), $S \gg L$. The inset displays a hypothetical spatial cut of observations transitioning from the unperturbed solar wind, through the foreshock and the transient structure, and finally crossing the planetary bow shock. Inset includes idealized observational profiles illustrate the evolution of the magnetic field ($|B|$) and energetic particle flux ($(F)$). The transient is characterized by a magnetic structure with a compressive edge and a depressed core, coincident with a localized burst of energetic particles. This peak flux in the upstream transient exceeds the intensities observed at the subsequent main bow shock crossing, illustrating the efficiency of the presented acceleration mechanism. Illustration by Ben C. Smith, Johns Hopkins Applied Physics Laboratory. \label{fig:illustration}}
\end{figure*}

\clearpage
\onecolumngrid
\section{Tables}

\begin{table}[ht]
\centering
\caption{Properties of the foreshock transient observed by Juno.}
\label{tab:mva}
\begin{tabular}{lcc}
\hline
\textbf{Parameter} & \textbf{Symbol} & \textbf{Value} \\
\hline
Interval Duration     & $\Delta t$                   & $\approx$900 s (15 min)\\
Solar Wind Speed (X-JSO) & $\mathbf{v}_{\text{sw}}$     & $400$ km/s \\
MVA Quality Ratio         & $\lambda_{\text{int}}/\lambda_{\text{min}}$ & 5.82 \\
Boundary Normal (JSO)   & $\mathbf{n}_{\text{MVA}}$    & $[0.80, -0.58, 0.17]$ \\
Effective Speed         & $v_{\text{eff}}$             & $\approx 318$ km/s \\
Transient Scale Size      & $L$                          & $2.86 \times 10^5$ km\\
\hline
\end{tabular}

\vspace{0.5em}
\begin{minipage}{\columnwidth}
\justifying
\small
\noindent
Minimum Variance Analysis (MVA) was performed by combining data from periods bracketing the structure that correspond to a change in magnetic field direction. Specifically, the interval before the transient is taken as 12:30--12:40 UTC and after the transient as 13:02--13:10 UTC. $v_{\text{eff}}$ describes the effective motion of the foreshock transient and is defined through $v_{\text{eff}} = \mathbf{v}_{\text{sw}} \cdot \mathbf{n}_{\text{MVA}}$.
\end{minipage}
\end{table}

\begin{table}[ht]
\centering
\caption{Approximate scale sizes of foreshock transients.}
\label{tab:planet-scales}
\begin{tabular}{l c c}
\hline
Planet     & $L_{\rm typ}$ (km) & $L_{\rm ext}$ (km) \\
\hline
Mercury    & $1.5\times10^{3}$  & $1.0\times10^{4}$  \\
Venus      & $4.0\times10^{3}$  & $1.0\times10^{4}$  \\
Mars       & $1.0\times10^{4}$  & $4.0\times10^{4}$  \\
Earth      & $1.5\times10^{4}$  & $1.0\times10^{5}$  \\
Saturn     & $6.0\times10^{4}$  & $3.0\times10^{5}$  \\
Jupiter    & $3.0\times10^{5}$  & $2.0\times10^{6}$  \\
\hline
\end{tabular}
\vspace{0.5em}
\begin{minipage}{\columnwidth}
\justifying
\small
\noindent
Foreshock transient scales at different planetary bow shock environments. Scale sizes \(L\) are based on typical and upper‐bound values, expanded from the available literature \cite{uritsky2014active,valek2017hot}.
\end{minipage}
\end{table}

\begin{table}[ht]
\centering
\caption{Parameter ranges used for obtaining the the maximum particle energy range.}
\label{tab:scenario-params}
\begin{tabular}{l c c c}
\hline
Object     &  S (km)      & $V_{\rm sh}$ (km\,s$^{-1}$) & $B$ (nT)       \\
\hline
Mercury    & $5.0\times10^{3}$  & [100, 600]                   & [10, 40]       \\
Venus      & $8.0\times10^{3}$  & [100, 600]                   & [5, 15]        \\
Earth      & $1.0\times10^{5}$  & [100, 600]                   & [3, 10]        \\
Mars       & $1.0\times10^{4}$  & [100, 600]                   & [1, 5]         \\
Jupiter    & $6.0\times10^{6}$  & [100, 600]                   & [0.5, 2.0]     \\
Saturn     & $1.5\times10^{6}$  & [100, 600]                   & [0.1, 1.5]     \\
HH\,211    & $\sim1.05\times10^{11}$      & [50, 150]                    & [4, 10]       \\
SN\,1987A  & $\sim3.0\times10^{13}$       & [2000, 4000]                 & [0.1, 0.5]      \\
SN\,1006  & $\sim3.0\times10^{14}$       & [3500, 4500]                 & [0.1, 0.2]      \\
\hline
\end{tabular}
\vspace{0.5em}
\begin{minipage}{\columnwidth}
\justifying
\small
\noindent
 Each astrophysical and planetary shock environment is associated with a system size (S), the shock velocity ($V_{\rm sh}$) and the upstream magnetic field ($B$) from available literature (see associated subsection in methods).
\end{minipage}
\end{table}

\clearpage
\onecolumngrid

\end{document}